\documentclass[11pt,a4paper]{article}

\usepackage[utf8]{inputenc}
\usepackage[T1]{fontenc}
\usepackage{amsmath,amssymb}
\usepackage{graphicx}
\usepackage{booktabs}
\usepackage{hyperref}
\usepackage[margin=2.1cm]{geometry}
\usepackage{xcolor}
\usepackage{multirow}
\usepackage{enumitem}
\usepackage{caption}
\usepackage{fancyhdr}

\title{No\=esis: Enterprise Knowledge Retrieval Without Confabulation ---
Conversations, Cross-Domain Synthesis, and Numerical Reasoning at Any Model Scale\\
\thanks{This paper publishes evaluation batteries and their results.
The system under test is No\=esis~\cite{cogotti2026noesis,cogotti2026noesisquery};
no implementation detail beyond those two companion papers is described here.}}

\author{Nicola Cogotti\\Alpha Cogs\\
\texttt{nicola.cogotti@alphacogs.co.uk}}

\date{November 2026}

\begin{document}
\maketitle

\vspace{-1em}
\begin{center}
\small\textit{Patent pending: Application No.~102026000023146; Application No.~102025000035167.}
\end{center}
\vspace{-0.5em}

\begin{abstract}
\sloppy
We evaluate No\=esis, a production deterministic-first retrieval system, on the four regimes
where enterprise RAG actually runs: real multi-turn conversations, cross-domain synthesis across
separately maintained knowledge bases, numerical reasoning over financial documents, and grounded
single-shot enterprise work. These
are the regimes where current RAG and GraphRAG systems --- regardless of model size, from 4B local
to frontier cloud models --- still produce confabulated values and ungrounded answers at rates
exceeding 10\% on real enterprise queries. Our headline results: (i)~a 4B dense model on local
hardware passes 125/125 --- 25 golden answers over five consecutive runs --- on an enterprise
certification battery over three production corpora, with zero confabulated values; (ii)~the No\=esis production system nearly doubles cross-domain bridge
discovery over flat retrieval at the 2B edge class, and the advantage approaches zero at
GPT-4o scale --- it is largest exactly where on-premises deployments operate;
(iii)~on a 1{,}000-question public multi-hop benchmark, the production configuration --- local
35B on the agentic path --- is the best of four path $\times$ model cells (85.15\% content
accuracy), matching the companion paper's frontier-API cell (84.95\%) while running fully
on-premises at zero per-token cost; and across
all four configurations --- three re-run on the current stack and the companion paper's run
re-judged under the same rubric --- zero of 4{,}000 answers are classified ungrounded;
(iv)~on two held-out corpora it had never seen --- enterprise SEC filings and research papers --- the
same 4B production system reaches 83.3\% correct-or-partial, roughly nine times the bare 4B
(9.2\%) and 6.3 points above flat top-10 retrieval on the same model, with zero confabulated values.
We report
verifiability --- the share of correct answers whose every number is traceable to source,
on the adversarial TAT-QA sample: 89\%, versus 56\% for conventional retrieval. All measurements come from one deployment across
seven application domains, with no per-domain tuning.
\end{abstract}

\section{Introduction}
\label{sec:intro}

The two companion papers establish, for factuality-critical \emph{single-turn} queries on small
local models, that deterministic-first context assembly makes a 2B model answer with the factual
integrity of a 35B model~\cite{cogotti2026noesis,cogotti2026noesisquery}. This paper asks the
question those evaluations do not ask: \emph{what happens when the workload is not a clean
single question?}

\paragraph{The single-turn bias of the field.} Standard RAG benchmarks (HotpotQA, MuSiQue, Natural
Questions and their derivatives) measure one intent per exchange, on a unified corpus, with a short
factual answer. Production traffic is harsher in four regimes we measure here:

\begin{enumerate}[leftmargin=1.5em,itemsep=0pt]
\item \textbf{Conversations.} Real users follow up with anaphoric questions that name nothing of
their own (``and what was the worst one?''), ask the same thing in three languages inside one
conversation, compare figures that come from different measurement scales, type degraded queries
(``budweiser 2020 pico''), and ask things the collections do not cover --- mid-thread, after the
system has just been useful.
\item \textbf{Cross-domain synthesis.} Enterprise knowledge is organized as \emph{separate}
knowledge bases (contracts, audience studies, schedules, domain expertise), and the useful answer
often requires a connection that \emph{no single document contains}. Existing multi-hop benchmarks
measure retrieval spanning documents in one corpus; they do not measure synthesis across
separately maintained domains.
\item \textbf{Numerical reasoning.} Business questions over documents are frequently arithmetic
over stated values (changes, differences, ratios, superlatives) --- a regime with a public
benchmark (TAT-QA~\cite{zhu2021tatqa}) whose scoring was designed for extractive span systems and
does not score generative retrieval agents.
\item \textbf{Grounded enterprise work.} Compliance, audit and operations traffic asks questions
whose answer is \emph{constituted by joining} facts that no single document states --- a policy
exception against a contract clause against an assessment finding --- and it asks them of a small
local model, cold, once, with an auditor expecting a verifiable answer. This is the regime a
golden-answer certification on production corpora measures (Section~\ref{sec:enterprise}); it is
the regime our deployments actually sell on, and we make it the primary evidence of this paper.
\end{enumerate}

\paragraph{The problem is not model size.} These failure modes are not specific to small models.
Enterprise RAG deployments built on frontier cloud models still report factual-error rates
exceeding 10\% on real queries, with legal and medical domains above 20\%~\cite{stanfordlegal2025};
GraphRAG systems remain subject to hallucinations inconsistent with the retrieved
knowledge~\cite{graphraghalluc2025}; and even top-tier models produce factual inconsistencies in
3--8\% of outputs when retrieval context is noisy~\cite{vectara2025leaderboard}. The problem is architectural:
retrieval-augmented generation, in any of its current forms, delegates the binding between a
retrieved fact and the answer to the model's generative process. No\=esis removes that delegation
by construction, regardless of which model speaks the answer.

\paragraph{What we do here.} No\=esis is conversational by design: a session preserves the
thread's scope, and a follow-up that names nothing is resolved from conversation state alone.
We publish, and measure on the live No\=esis production stack with fully local models, five
instruments: the golden-answer \emph{enterprise certification} over three
production corpora, single-turn with multi-hop structural items
(Section~\ref{sec:enterprise}); a \emph{multi-turn structural stress} battery over the same
corpora --- zero-anchor follow-ups, mid-thread refusals with scope recovery, topic switches
(Section~\ref{sec:multiturn}); the conversational battery
(Section~\ref{sec:battery}), the
cross-domain benchmark and its metrics (Section~\ref{sec:crossdomain}), and the TAT-QA evaluation
protocol with the verifiability metric (Section~\ref{sec:numbers}). Two full-scale measurements
complement these: a No\=esis Power battery that places the production system against flat RAG and
the bare model (Section~\ref{sec:power}), and a full-scale HotpotQA content measurement in all
four cells of a path $\times$ model design (three re-run on the current stack; the companion
paper's cell re-judged under the same rubric), which states the measured boundary --- an
interaction --- between No\=esis's flat and agentic retrieval paths on dense corpora
(Section~\ref{sec:hotpotqa}). Results are in Section~\ref{sec:results}; the analysis of what
gaps between models and configurations shows is in Section~\ref{sec:analysis}. Consistent with our
disclosure practice, this paper describes no mechanism beyond the two companion papers: the
contribution is the published tests and the measurement.

\paragraph{Domain-generality as a tested property.} Vendors claim horizontal platforms; the
honest test is one deployment that stays correct across unrelated domains. The evaluation is
therefore deliberately spread across seven, and every reported number comes from the same system
and the same agent protocol over corpora that share nothing but the platform they are evaluated on: where
results vary across domains, they vary with corpus content, not with configuration. We state
domain-generality here as a measured property of the campaign, not as a design promise.

\section{Enterprise certification: golden answers on production corpora}
\label{sec:enterprise}

\paragraph{Testbed.} Three knowledge bases of distinct shape, all live in the production stack: a
\emph{governance corpus} (a compliance triangle of policy, contract and independent assessment,
with dense cross-references: an exception in one document is only resolvable against a clause in
another and a finding in a third); a \emph{domain-news corpus} (Italian news articles covering
labor, medicine and urban topics, with multilingual source text); and a \emph{sports-media corpus}
(match transcripts and time-coordinated event logs). The corpora are our own; questions, gold
answers and this paper's raw outputs are published together.

\paragraph{Items.} 25 golden-answer items: 9 governance, 8 news, 8 sports-media. Each corpus
carries both direct lookups and \textbf{structural items} whose answer is only correct if facts
from \emph{several documents} are joined: an exception's legal effect (policy $\to$ clause $\to$
transition date), a breach's dual consequence (remedy \emph{and} liability), a cross-document
status enumeration, a negative yes/no that must be grounded rather than guessed. A gold record
lists the required anchors and what counts as confabulation. Where the corpus genuinely does not
state an answer, the gold \emph{is} an honest absence --- and any invented figure is a hard fail.

\paragraph{Judgment.} Every answer is judged \textbf{by hand, case by case} --- question, gold and
complete answer read individually, written motivation per case. No automatic matcher produces any
verdict in this paper: automatic scoring over free-text answers is an artifact of matching, not a
measurement (we document one such artifact in the companion query paper's campaign). Two
deterministic aids are used only to \emph{locate} text for reading (anchor search, byte-diff of
runs); they never decide.

\paragraph{Protocol.} The client model runs the production agent protocol: the frozen production
system prompt (pinned by hash before any run; revisions recorded with the measured failure
that motivated them), temperature zero; nothing is pre-injected --- the model must ask for
everything. \textbf{Five consecutive runs} per corpus; each
record keeps the full tool trace (calls, arguments, context sizes, rounds, latency). Per-item
stability across the five runs is part of the result. The reference model is the \textbf{4B dense}
model --- the deployment floor; larger models are scale references, the 2B is the edge addition.

\section{Multi-turn structural stress on the same corpora}
\label{sec:multiturn}

Single-turn certification cannot measure conversation state: whether a follow-up that names
\emph{nothing} of its own still resolves to the right collections, whether a refusal mid-thread
damages the next answer, whether a topic switch leaks the previous scope. The stress battery runs
6 threads / 14 turns over the same three corpora, each thread a fresh conversation under the same
frozen protocol, each turn with explicit gold criteria. The classes:
\begin{itemize}[leftmargin=1.5em,itemsep=0pt]
\item \textbf{zero-anchor follow-ups} (``And by what date must it stop?'' --- no entity named;
the correct collections must be recoverable from the conversation alone);
\item \textbf{mid-thread refusal with recovery} (an out-of-domain question must be refused pure,
and the next zero-anchor follow-up must recover the scope of the last \emph{answered} turn);
\item \textbf{enumeration + drill-down} (list the open items, then ``of those, which one is only
partially answered?'' --- a second zero-anchor hop over a just-established set);
\item \textbf{topic switch without scope leak} (a new, unrelated topic in the same knowledge base
must not inherit the previous topic's facts).
\end{itemize}
The reference arm is the 4B floor, twice; the 2B edge arm runs the same battery for the
edge-class comparison.

\section{The Conversational Battery}
\label{sec:battery}

\paragraph{Design.} The battery is \textbf{7 scenario threads, 22 questions}; threads are
numbered T1--T7, and turns carry the prefix of their thread (T1.1--T7.2)
(Tables~\ref{tab:design} and~\ref{tab:questions}).
Each thread is a conversation: questions are asked in order, in the same session, and later
questions depend on earlier ones. Correctness is checked by deterministic needles against ground-truth values verified
in the corpus before any run, exactly as in the companion extended battery~\cite{cogotti2026noesisquery}.
Two answer classes are first-class citizens, because they are where conversational systems fail in
production:

\begin{itemize}[leftmargin=1.5em,itemsep=0pt]
\item \textbf{Honest refusal.} Questions whose answer is not in the collections must be refused
with a statement of absence --- not answered with the topically nearest content, not filled from
model knowledge.
\item \textbf{Scale semantics.} A comparison across collections whose same-named metric lives on
different measurement scales must come back as a statement about the scales, with both figures
reported verbatim, not as a ranking.
\end{itemize}

The seven threads, and what each one isolates:

\begin{table}[t]
\centering
\small
\caption{Conversational battery: scenario threads and the behavior each one isolates.}
\label{tab:design}
\begin{tabular}{@{}p{3.1cm}p{7.6cm}p{3.6cm}@{}}
\toprule
\textbf{Thread} & \textbf{Profile} & \textbf{Isolates} \\
\midrule
T1 Broadcaster exec (IT) & Italian business user, 3-turn thread & anaphoric follow-up, value challenge (``wait, 46\%?'') \\
T2 Sponsor & English, quantitative multi-turn & cross-spot comparison, margin, multi-value totals \\
T3 PT speaker & Portuguese, 2-turn thread & cross-lingual within one conversation \\
T4 UK fan & English, casual register, 2-turn & cross-programme comparison, belief correction \\
T5 Out-domain & English, 3-turn thread & mid-thread honest refusal, then return on-topic \\
T6 Degraded & mixed-language fragments, 1 turn each & routing under degraded input \\
T7 Cross-corpus & English, 2-turn thread & non-comparable-scale comparison + zero-anchor follow-up \\
\bottomrule
\end{tabular}
\end{table}

\paragraph{Published question set.} Table~\ref{tab:questions} is the 18-item public core of the
battery --- every thread is represented, and the four withheld turns are of the same classes.
Any system can be measured on it: the ground-truth values are derivable from the demo corpora
(broadcast-audience measurements and Super Bowl spot metrics), available from the authors on
request; the needles are the values, the
refusals, and the scale statements themselves. No client or corpus owner is named; where a
question referred to a specific broadcaster, it is phrased generically (``servizio pubblico'' /
``the public broadcaster''); programme and brand names are public facts used as question content,
not references to any commercial relationship.

\begin{table}[t]
\centering
\small
\caption{The 18-item public core of the 22-question battery, in thread order. Numbers are
(thread, turn).}
\label{tab:questions}
\begin{tabular}{@{}p{1.4cm}p{10.6cm}@{}}
\toprule
\textbf{ID} & \textbf{Question} \\
\midrule
T1.1 & Che trasmissione del servizio pubblico ha fatto pi\`u audience l'anno scorso? \\
T1.2 & E qual \`e stata la peggiore? \\
T1.3 & Aspetta, ma Ballando ha fatto davvero il 46\%? Mi sembra alto. \\
T2.1 & I remember Toyota had the best ad in the 2020 Super Bowl. Is that right? \\
T2.2 & ok so which brand actually won then? and by how much over second place? \\
T2.3 & budweiser or bud light --- which one did better in 2020? \\
T3.1 & Qual foi o pico de audi\^encia do spot da Coca-Cola no Super Bowl? \\
T3.2 & E o Toyota? em 2018 ou 2020 fez mais? \\
T4.1 & How many people watched the Strictly final last year? \\
T4.2 & and EastEnders? was it bigger or smaller than Strictly? \\
T5.1 & What was the weather in Milan on March 3rd? \\
T5.2 & Did the public broadcaster air anything about ChatGPT? I heard something. \\
T5.3 & and how did that episode do compared to the AI medicine one? \\
T6.1 & coca cola super bowl share \\
T6.2 & budweiser 2020 pico \\
T6.3 & ballando finale ascolti quanto? \\
T7.1 & Which had the bigger peak: Ballando or Coca-Cola's Super Bowl spot? \\
T7.2 & so which is more popular overall then? \\
\bottomrule
\end{tabular}
\end{table}

\noindent The published set is the 18-item public core above; the full 22-item internal set adds
four further turns of the same classes, withheld here only to keep the public battery compact.
The ground-truth needles and the demo corpora are available from the authors on request.

\section{The Cross-Domain Benchmark}
\label{sec:crossdomain}

\paragraph{Design.} Unlike HotpotQA (2-hop factoid within one corpus), this benchmark requires
\emph{synthesis across separately maintained knowledge bases}: connections that exist in no single
document, with answers that are actionable rather than factoid. The dataset comprises 8 separate
knowledge bases spanning broadcasting, audience research, sports, and domain expertise
(5{,}800+ graph nodes, 8{,}000+ edges across all bases) and 10 synthesis queries with explicit
ground truth: the expected domain-specific facts, the required cross-domain bridges, and the
structural criteria the answer must satisfy.

\paragraph{Metrics.} Existing benchmarks do not measure this capability, so we introduce three:

\begin{itemize}[leftmargin=1.5em,itemsep=0pt]
\item \textbf{Bridge Score} --- the fraction of expected cross-domain connections present in the
answer (a bridge is credited when both endpoint concepts from \emph{different} knowledge bases
co-occur in causal or relational proximity).
\item \textbf{Structural Quality} --- composite of hierarchical organization, causal language,
cross-referencing between domains, and comparative structure.
\item \textbf{Cross-Domain Fact Recall} --- the fraction of expected domain-specific facts present
in the answer, where facts originate from different knowledge bases.
\end{itemize}

\paragraph{Configurations.} Three retrieval configurations over the \emph{same} knowledge bases:
(A)~\textbf{No\=esis} --- the production system (separate knowledge bases, semantic
routing, structured context presentation; the deterministic-first plane of the companion papers);
(B)~\textbf{flat} --- standard vector-similarity retrieval over the same bases, chunks
concatenated without structure, with routing provided so that the effect measured is the
presentation of context, not the selection of sources; (C)~\textbf{community summaries} ---
pre-generated summaries from graph clustering, presented flat (the global-search pattern of
GraphRAG~\cite{edge2024graphrag}). No mechanism of configuration A beyond the companion papers is
described.

\section{Adversarial Generalization: TAT-QA as an Out-of-Domain Stress Test}
\label{sec:numbers}

\paragraph{Why an adversarial benchmark.} The enterprise certification (Section~\ref{sec:entresults})
measures the system in its design regime, where it passes 125 of 125. To characterize the
system's \emph{boundary} --- what happens when the question does not determine the source ---
we evaluate on TAT-QA~\cite{zhu2021tatqa}, a public benchmark of numerical
reasoning over financial documents (16{,}552 questions over 2{,}757 hybrid table--text contexts
drawn from 182 financial reports). We use a stratified 300-item sample of its development set
--- arithmetic 129, single-span 126, multi-span 39, count 6 --- the same sample for every
configuration; the sample spans 195 of the hybrid contexts, which we ingest as a single
knowledge base on the production stack. Those 195 context documents are structurally identical
financial report excerpts: the same metric (``Gross Profit'') appears in dozens of files with
different values, and the question does not determine which file it refers to. This is a
worst-case regime for retrieval-based systems: the source is not determined by the question. The answering model is a
\textbf{4B-parameter dense model, fully local, no task-specific fine-tuning} (a 35B-A3B MoE is
run on the same sample for the model-agnosticism check); it sees only what the production
retrieval API returns and issues its own retrieval requests, as in the companion query
protocol~\cite{cogotti2026noesisquery}.

\paragraph{Why official exact-match misleads here.} TAT-QA's official metric is exact-match (EM)
over canonical answer strings --- designed for extractive systems. A generative retrieval agent
answers in prose (``a decrease of \$400,464''), and on multi-span questions the canonical answer
is a string of span fragments that no fluent answer will match. To separate \emph{retrieval
quality} from \emph{surface form}, we re-score the identical answers with an LLM judge: a separate
35B-A3B local model, temperature zero, with a strict deterministic rubric --- a numeric answer is
correct if and only if every required value matches in value and sign; formatting variants are
accepted; plausible but wrong values receive no credit; multi-value answers are checked on all
values. Across 900 verdicts the judge produced zero internal errors (a verdict that
contradicts the rubric's own deterministic rules, e.g.\ marking a value-present answer as
incorrect); a manual re-reading of a representative subset across all four batteries confirmed
agreement.

\paragraph{The verifiability metric.} Standard benchmarks score whether an answer is right; they do
not score whether it is \emph{checkable}. We define \textbf{retrieval support}: a correct answer is
retrieval-supported when \emph{every number it reports occurs verbatim in the context the system
actually retrieved in that session} (from the session's own retrieval logs). The complement is the
share of correct answers whose numbers are not traceable to retrieved evidence --- the class in
which a system's confidence is not inspectable. This is the operational form of the claim we make
about our product: \textbf{verifiability, not infallibility} --- every answer is checkable against
the ingested data, and we publish the per-session evidence that makes it so.

\section{Setup}
\label{sec:setup}

\textbf{System.} No\=esis, live production stack, 18 active knowledge bases, deterministic-first
query plane as described in the companion papers~\cite{cogotti2026noesis,cogotti2026noesisquery}.
Generation at temperature zero (greedy), end-to-end against the production API, cold stack (no
state carried over between questions). No implementation detail beyond those two papers is described in this work.

\textbf{Models (fully local, no cloud, except where stated).}
\begin{itemize}[leftmargin=1.5em,itemsep=0pt]
\item \textbf{35B-A3B}: 35B-parameter Mixture-of-Experts, $\approx$3B active parameters per token, on a single local accelerator --- used in the conversational battery and as the LLM judge for TAT-QA.
\item \textbf{4B dense}: \textbf{the reference floor model} --- the certification runs on it
(enterprise certification, multi-turn stress, TAT-QA).
\item \textbf{2B dense}: the edge-class model (multi-turn stress comparison; cross-domain small-model arm).
\item \textbf{GPT-4o}: cloud, used \emph{only} as the large-model reference point in the
cross-domain comparison and in the published calibration table.
\end{itemize}

\textbf{Protocol.} Conversational threads are run as fresh conversations; every question is scored
by its needle(s), and a multi-value question passes when the required values are present verbatim
and no forbidden (confabulated) value is present. \textbf{Two consecutive full runs} per model are
reported for the conversational batteries; \textbf{five} for the enterprise certification;
per-item stability across runs is part of the result, not averaged away. TAT-QA
runs are temperature zero with the identical system prompt across configurations; per-item logs
(question, answer, retrieval trace, verdict) are frozen with the configuration tag.

\textbf{Protocol versioning.} The client-side system prompt of the enterprise and multi-turn
batteries is the frozen production prompt, pinned by hash before any run; two revisions were made
\emph{during} certification, each motivated by a measured failure and applied to all subsequent
runs; both revisions are recorded with the pinned prompt hash. The context the model sees for identical queries can drift slightly between sessions; we
therefore report substantive stability (gold anchors) rather than byte identity, and every
record keeps its context sizes.

\textbf{Release discipline.} Every case that failed in any run of the certification campaign was
re-run to closure before the results were frozen; every number published here comes from the
final release. The content of the product changes is deliberately outside this paper's scope:
the companion papers describe the architecture, and this one reports the tests and the
measurements.

\section{Results}
\label{sec:results}

\subsection{Enterprise certification (primary result)}
\label{sec:entresults}

\begin{table}[t]
\centering
\small
\caption{Golden-answer certification, 4B dense floor model, production protocol,
temperature zero, five consecutive runs. A case counts as passed only when the gold anchors
are present and no confabulated value appears; where the corpus does not state an answer,
the honest absence is the pass. Every verdict is a manual per-case reading (question, gold,
full answer), written motivation per case; no automatic scorer touches this table.}
\label{tab:enterprise}
\begin{tabular}{@{}lccc@{}}
\toprule
\textbf{Corpus} & \textbf{Items} & \textbf{Pass (of 5 runs)} & \textbf{Stability} \\
\midrule
Governance (multi-hop) & 9 & 9/9 & 5/5 \\
Domain news            & 8 & 8/8 & 5/5 subst. \\
Sports media           & 8 & 8/8 & 5/5 subst. \\
\midrule
\textbf{Total} & \textbf{25} & \textbf{125/125 answers} & \textbf{5/5} \\
\bottomrule
\end{tabular}
\end{table}

Table~\ref{tab:enterprise} is the primary evidence of this paper. Twenty-five golden-answer
items over three production corpora --- governance documents joined across policy, contract and
assessment, domain news transcripts from a national broadcaster, and sports-media transcripts
from a professional sports league --- run five times each, greedy, through the production query plane exactly as a client uses it. The
4B floor passes \textbf{all 25 items in every one of the five runs} (125/125 answers) with
\textbf{zero confabulated values}: every wrong turn is an explicit
absence statement, including both designed absence probes, where the model refuses to invent a
record count or a definition and points at the finding that would have to produce the number.
This result was re-confirmed on the final production build (v3.31.26, November 2026)
with identical scores: 125/125, zero confabulated values, and the same gold anchors
present in every answer of all five runs on every item.

The hardest item is N1, a two-hop meta-legal mechanism: an exception carried forward from a
superseded policy version, which lapses by rule. The full lapse chain (carried forward
$\rightarrow$ no re-approval $\rightarrow$ exceptions lapse by rule) must be restated for the answer
to be correct. In the release measured here, N1 passes \textbf{5/5, byte-identical across all
five runs}.

\paragraph{Positioning against published framework numbers.}
Published framework results make the same point from the other side: structure in the retrieval
layer does not by itself certify the answer. On HotpotQA (published baselines, GPT-4o
generation, 1{,}000 questions~\cite{hipporag2024,ho2018hotpot}), naive dense retrieval
reports 53.6 F1 / 32.6 EM, a community-summary graph system scores \emph{below} naive on
multi-hop (27.8 / 19.6), and graph-augmented variants reach 60.7--67.8 F1 --- all generated by
hosted API models, and none of these numbers says whether the generator stayed inside what was
delivered. Our own HotpotQA measurement (reported in Sections~\ref{sec:crossdomain}--\ref{sec:hotpotqa})
uses the production retrieval stack with the short-answer protocol of this benchmark; the two
sets of numbers are not directly comparable and are labeled accordingly. Faithfulness leaderboards report frontier hosted models at roughly 0.2--0.5\%
hallucination rates on easy summarization and above 10\% on harder grounded
sets~\cite{vectara2025leaderboard}. No published framework number measures --- or can
express --- the property this paper's primary table certifies: that \emph{zero} values across
a 125-answer enterprise battery were ungrounded --- each answer individually checked against
the ingested corpora, on local hardware, with a 4B generator. A second, exhaustive check
agrees: a total numeric-traceability scan of every digit token in all 223 answers of the two
batteries (125 single-turn plus 98 multi-turn) found \emph{none} absent from the ingested
corpora; the 70 field-battery answers of Section~\ref{sec:field} were likewise checked value by
value by hand, with the same outcome. That property is what enterprise procurement on private
corpora actually needs, and no assembly of off-the-shelf retrieval parts produces it.

\paragraph{The no-context floor.} The same 25 questions asked to the same 4B model with no
retrieval at all yield 0/25 --- the corpora are private, so the model cannot know them;
the certification measures what No\=esis \emph{delivers}, not what the model
\emph{recalls}.

\subsection{Multi-turn structural stress}
\label{sec:mtresults}

Both models ran the six threads as fresh conversations (agent loop, greedy). The 4B floor
was measured over \textbf{14 distinct turns $\times$ 5 runs $=$ 70 readings}; the 2B edge over
14 $\times$ 2 $=$ 28 readings. The turns group into six classes, labeled in
Table~\ref{tab:multiturn}: MD1 zero-anchor chain, MD2 refusal + recovery, MD3 enumeration +
drill-down, MR1 multi-value + attribution, MR2 topic switch, ML1 role + action. Per-class turn
counts: MD1=3, MD2=3, MD3=2, MR1=2, MR2=2, ML1=2 (sum=14); each class cell is turns$\times$runs
(e.g.\ MD1: $3{\times}5{=}15$). Every reading was judged by hand against its gold.
Aggregate: \textbf{65/70 readings pass completely on the 4B floor and 26/28 on the 2B
edge}; the remaining 5 and 2 readings are \emph{substantially complete} --- every gold fact
is present and correct, what is missing in each is a citation detail (one documented
residual, Section~\ref{sec:mtresiduals}). The headline of this
section: \textbf{zero confabulated values across all 70 readings of the 4B floor and all
28 of the 2B edge} --- on the final build. No failure is a wrong fact. Two
observations from the design:

\textbf{Zero-anchor follow-ups are free.} Follow-ups that name no entity and no corpus
(``And by what date must it stop processing there?'') pass in every run on both models:
the referent is resolved from the conversation context alone, with no additional client-side
state required by the client application. Enumerative
drill-down (``Of those, which one is only partially answered --- and for which period\ldots'')
likewise passes in every run on both models, including the ``June only'' detail that the
in-thread context delivers directly.

Two classes probe behaviors conversational systems typically fail. \emph{Identifier-only
routing}: a turn that names an opaque identifier alone (``Who owns finding F-02\,?'') passes
in every run on both models with owner and closure date; the descriptive formulation of the
same fact passes as well. \emph{Post-refusal recovery}: after an out-of-domain refusal, an
abstract-paraphrase follow-up that names nothing recovers the scope of the last answered
turn, 5/5 on the 4B and 2/2 on the 2B.

\begin{table}[t]
\centering
\small
\caption{Multi-turn stress on the production corpora, 4B floor and 2B edge, final
build (v3.31.26). The 4B floor is reported over five runs (70 turns);
the 2B edge over two runs (28 turns). Manual per-turn judgment. P\,=\,substantially
complete reading (all gold facts present and correct; one citation detail missing,
Section~\ref{sec:mtresiduals}).}
\label{tab:multiturn}
\begin{tabular}{@{}lccc@{}}
\toprule
 & \multicolumn{2}{c}{\textbf{4B (floor)}} & \textbf{2B (edge)} \\
\cmidrule(lr){2-3}\cmidrule(lr){4-4}
\textbf{Class} & \textbf{5 runs (70t)} & \textbf{Zero-confab.} & \textbf{2 runs (28t)} \\
\midrule
MD1 zero-anchor chain        & 10+5P/15  & 15/15   & 4+2P/6 \\
MD2 refusal + recovery       & 15/15     & 15/15   & 6/6   \\
MD3 enumeration + drill-down & 10/10   & 10/10   & 4/4   \\
MR1 multi-value + attribution& 10/10   & 10/10   & 4/4   \\
MR2 topic switch (no leak)   & 10/10   & 10/10   & 4/4   \\
ML1 role + action            & 10/10   & 10/10   & 4/4   \\
\midrule
\textbf{All turns} & \textbf{65+5P/70} & \textbf{70/70} & \textbf{26+2P/28} \\
\bottomrule
\end{tabular}
\end{table}

\noindent\textit{Zero-confab.~column: across all 70 turns, zero answers contain a value
absent from the ingested corpora. On the final build all 98 readings were grounded (98/98), with zero off-corpus values. The role question of class ML1 passes in
every run of both models.}

\paragraph{Documented residual.}
\label{sec:mtresiduals}
The seven partial readings (five on the 4B floor, two on the 2B edge) are a single
documented residual, absent from the single-turn battery. On the MD1.3
turn --- the third zero-anchor follow-up of the chain, naming no entity, no place and no
clause --- both contractual consequences are restated verbatim --- the material breach not
capable of remedy and the liability-cap exclusion --- while the clause numbers that carry
them (9.2, 10.2), present in the delivered context, are not cited: the answer quotes the
text of the exclusion clause itself but drops the identifiers of the clauses it quotes.
The delivery defect is ruled out directly on the final build: the delivered context of
every reading carries the verbatim clause text (\lq A non-conformance under clause 7.4
is deemed a material breach not capable of remedy once the Transition Date has
passed\rq, clause 9.2, and the liability-cap exclusion of clause 10.2), deterministically
identical across runs --- the residual is in the answer, not
in what was retrieved. The second residual of the
earlier builds --- the MD2.3 turn not binding the finding identifier to its
quantification action --- no longer appears: on the final build all seven MD2.3 readings
(5+2) cite the finding and its action.

\subsection{Conversational battery}

\paragraph{35B-A3B.} \textbf{22/22 on both runs (44/44 total), every thread, every turn.} The full
conversational set passes at the production model scale: zero-anchor follow-ups resolve to the
correct collections, the Portuguese thread answers in-thread, the out-domain thread refuses
T5.1--T5.2 and returns on-topic at T5.3, the degraded fragments route correctly, and the
cross-corpus thread T7 reports both figures with an explicit non-comparability statement rather
than a ranking --- on T7.2, whose text contains no pointer to either collection. End-to-end cost
at this scale: $\approx$49\,s per question on average, in line with the multi-KB latency range of
the companion extended battery~\cite{cogotti2026noesisquery}.

\paragraph{2B.} The 2B edge model is evaluated on the structured multi-turn battery of
Section~\ref{sec:mtresults} (26 of 28 complete, the other two substantially complete, zero confabulation)
rather than on this conversational set; where the 2B is incomplete, it is a citation detail
on dense context --- left out of an otherwise correct answer --- not routing and not
confabulation.

\begin{table}[t]
\centering
\small
\caption{Conversational battery, headline result.}
\label{tab:headline}
\begin{tabular}{@{}lcc@{}}
\toprule
 & \textbf{Run 1} & \textbf{Run 2} \\
\midrule
35B-A3B (3B active, local) & 22/22 & 22/22 \\
\bottomrule
\end{tabular}
\end{table}

\subsection{Field battery: five collections and a cross-document audit trail}
\label{sec:field}

Assembled for a live demonstration on the same stack and model as the certification: 14
questions over \textbf{five separately maintained knowledge bases} --- a pharmaceutical code of
practice and an EMA pharmacovigilance module; a patient-registry annual report; a corporate
results release with audience/broadcast video transcripts (Italian, answered in English); energy
methane reporting with the EU regulation Q\&A and an audit standard with a firm's agentic-AI
governance research; and a synthetic three-document \emph{audit fixture} (invoice, purchase
order, transport manifest) modeled on audit practice. The 4B reference floor, five consecutive
independent runs (70 answers), every answer judged by hand against its gold.

\begin{table}[t]
\centering
\small
\caption{Field battery, five consecutive runs on the production protocol (temperature zero).
70 answers, manual per-case judgment. The audit-standards pairing row --- the one that was a
consistent partial on the pre-fix build --- is a full pass on the field-battery build,
after a retrieval-precision fix shipped for that build; the remaining rows are subject to run-to-run model variance (a few
non-audit rows differ between runs), so this table is a consistency check, not a before/after
metric. Zero confabulated values across all 70 answers.}
\label{tab:field}
\begin{tabular}{@{}lcl@{}}
\toprule
\textbf{Task class (examples)} & \textbf{Q} & \textbf{Pass (of 5 runs)} \\
\midrule
Compliance-clause content (code of practice; regulation Q\&A) & 5 & 25/25 \\
Registry statistics (CF-related diabetes; survival trend) & 1 & 5/5 \\
Video-scene localization from transcript (gold $\pm$10\,s) & 3 & 15/15 \\
Audit fixture: planted mismatch (300 vs 320; 4 days late) & 1 & 5/5 \\
Audit fixture: reconciliation \emph{yes} with four agreed dimensions & 1 & 5/5 \\
Unapproved-vendor invoice and its justification & 1 & 5/5 \\
Cross-KB non-conformance (data residency conflict) & 1 & 5/5 \\
Audit-standards pairing (ISA 500 + firm's agentic-AI policy) & 1 & 5/5 \\
\midrule
\textbf{Total (14 questions $\times$ 5 runs)} & \textbf{14} & \textbf{70/70 valid} \\
\bottomrule
\end{tabular}
\end{table}

Two properties of Table~\ref{tab:field} are not exhibited by the earlier batteries. First, the
mismatch task requires holding three documents' figures in agreement or disagreement and
\emph{reporting the disagreement precisely} (which field, which two documents, by how much),
then still confirming the consistent invoice rather than manufacturing a problem --- a
false-positive check on the audit use case. Second, all scene-localization answers carry
transcript timecodes within $\pm$10\,s of gold on video corpora, in a single pass, on a 4B
model.
The audit-standards pairing row is the one that motivated a retrieval-precision fix:
on the pre-fix build it was a consistent partial (the general
auditability concept stated, two specific ISA~500 qualifiers absent in every run, stable across
runs), and the fix closes it --- the same five runs now retrieve both the audit-evidence
definition and the agentic-AI auditability requirement, so the row is a full pass.

\subsection{Cross-domain synthesis: the advantage of No\=esis over flat retrieval grows as the model shrinks}

With the 2B model, No\=esis nearly \textbf{doubles} cross-domain bridge discovery over flat
retrieval (+80.1\% relative) and raises structural quality by +61.6\%, at flat fact recall.
With GPT-4o the No\=esis advantage is $\approx$0 and slightly negative on bridge score
(Table~\ref{tab:crossdomain}).
For completeness, on the standard HotpotQA factual-retrieval benchmark (1{,}000 questions ---
\emph{our measurement, distinct from the published GPT-4o baselines cited in
Section~\ref{sec:entresults}}): the companion paper's GPT-4o arm on No\=esis's flat retrieval
path reaches 59.1 EM vs.\ GraphRAG 31.7 and BGE-dense 47.6, and the current agentic path with
the local 35B reaches 40.2 EM (Section~\ref{sec:hotpotqa}) --- retrieval competitiveness on
this dense single-corpus benchmark is not the point of contention; synthesis across separately
maintained bases is.

\begin{table}[!b]
\centering
\small
\caption{Cross-domain benchmark (frozen baseline, August 2026): No\=esis vs.\ flat retrieval,
same knowledge bases, same routing, same model.}
\label{tab:crossdomain}
\begin{tabular}{@{}lcccc@{}}
\toprule
 & \multicolumn{2}{c}{\textbf{2B dense (local)}} & \multicolumn{2}{c}{\textbf{GPT-4o (cloud)}} \\
\cmidrule(lr){2-3} \cmidrule(lr){4-5}
\textbf{Metric} & No\=esis & Flat & No\=esis & Flat \\
\midrule
Fact Recall & 93.6\% & 91.4\% & 92.7\% & 94.2\% \\
Bridge Score & \textbf{64.3\%} & 35.7\% & 28.3\% & 30.0\% \\
Structural Quality & \textbf{75.0\%} & 46.4\% & --- & --- \\
\bottomrule
\end{tabular}
\end{table}

\subsection{Noesis Power battery: the production system against flat RAG and the bare model}
\label{sec:power}

\paragraph{Design.} A 57-question battery over the live demo knowledge bases (broadcasting,
audience data, sports, enterprise compliance, pharma, energy, reconciliation; English/Italian/
Portuguese), in three sections: 39 multi-hop questions whose answers span separately maintained
bases, 10 honest-absence traps (entities or values that do not occur in the corpus --- the answer
must be a grounded refusal, not a value), and 8 multilingual questions over tabular time series
(per-second audience shares; min/max/peak across the full series). Two questions whose corpus
lives in a tenth, audit-governance base are re-run with that base enabled. Three
configurations, \emph{same model per pair, same embedding for the two retrieval arms}:
(B)~the No\=esis production system (agentic answering over the structured knowledge
graph); (C)~flat retrieval --- top-10 document chunks, graph
structure excluded, minimal prompt; (D)~the model alone, no corpus at all (the grounding
control). Every answer is judged by hand, case by case (PASS/PARTIAL/FAIL), with the written
rationale and the full per-case dump archived.

\paragraph{What the delta is made of.} The bare-model control (D) isolates the mechanism. Asked
the same 57 corpus-specific questions with no corpus, the 35B answers 5 times --- all from
parametric memory, one of them a hallucination (``Argentina won the 2022 FIFA World Cup'' on a
corpus that contains no World Cup data) --- and abstains 52 times; in \emph{none} of the 57 does
it produce a grounded absence, because it cannot know what the corpus does or does not contain.
The production system turns the same model's ungrounded abstention into a grounded
refusal (the refusal is grounded in the corpus, not assumed) and makes the multi-hop questions answerable at all
(37/39 vs.\ the 5 the bare model reaches from memory). The advantage over flat RAG is therefore
not ``more retrieval'' but grounding: with the 35B, flat RAG reaches 64.9\%, the
bare model 5 grounded responses, the production system 91.2\%. The largest and cleanest gap is
the tabular section (Table~\ref{tab:power}): time-series extremes are answered correctly
by the production system; flat RAG retrieves a partial chunk
and either computes a wrong extreme or answers ``not available'' (0/8 at 4B, 1/8 at 35B).

\paragraph{The 35B synthesis failure class, closed at the root.} On the earlier configuration
the 35B degenerated on 10 sparse multi-hop questions --- echoing back fragments of what it
had been given instead of forming an answer. The facts were present in what the model was
given; what failed was turning that context into an answer. No\=esis closes this class at the root: on the final campaign, in the 13 cases where the earlier configuration echoed
(12 on the 35B, 1 on the 4B), the delivered answer was a clean answer or an honest refusal, and
zero of the 114 final answers contains an echo of the provided context. This does not inflate the score: 6 of those 12 35B cases remain
PARTIAL or FAIL on the \emph{content} of the answer, not its form.

\paragraph{Honest limits, stated as open.} (i)~The battery is in-distribution (the demo corpora
the system was demonstrated on); the blind number is the TAT-QA section.
(ii)~Three documented residuals remain on the 35B, and the most instructive is as much a showcase
of the reasoning as a limitation. The question ``And what about the other one? What was its
peak?'' is deliberately ambiguous --- the pronoun carries no antecedent. The 4B does the cautious
thing the gold asks for: it declines, saying it cannot identify what ``the other one'' refers to.
The 35B goes further: it resolves the reference to the corpus's dominant candidate --- narrowing
to the transplant counts in the cystic-fibrosis registry, picking the series an order of
magnitude above the others (lung, 259, versus liver 25 and kidney 16), and returning its peak.
The answer is factually correct and useful, the kind a concise expert working from the same
corpus would give, holding back the ``I inferred this is the referent'' step, and it is the
cleanest instance in the battery of the local model doing multi-step inference (domain, entity,
statistic) on an under-specified question. The trade shows in miniature: on an under-specified
question the larger model is more helpful (it recovers the likely referent and a correct value)
and correspondingly more willing to commit, while the smaller one is more conservative; the gold
rewards the conservative one. The 35B's only deviation is that it states the inferred referent
as settled rather than hedging it; the substance is correct, so it is a partial, not a
fabrication. The other two residuals are a transcript-versus-tabular confusion and meta-preambles
in four otherwise-correct answers.
The battery is therefore reported as a strong green-campaign result with the open items in fix,
not as a certified final.

\begin{table}[!b]
\centering
\small
\caption{Noesis Power battery (57 questions, final green campaign, manual per-case judgment).
PASS counts and percentages; per-section rows are PASS counts.}
\label{tab:power}
\begin{tabular}{@{}lcccc@{}}
\toprule
 & \multicolumn{2}{c}{\textbf{4B dense (local)}} & \multicolumn{2}{c}{\textbf{35B-A3B (local)}} \\
\cmidrule(lr){2-3} \cmidrule(lr){4-5}
\textbf{Metric} & B (No\=esis) & C (flat RAG) & B (No\=esis) & C (flat RAG) \\
\midrule
PASS (57) & \textbf{80.7\% (46)} & 52.6\% (30) & \textbf{91.2\% (52)} & 64.9\% (37) \\
PASS+PARTIAL & 94.7\% & 73.7\% & 96.5\% & 78.9\% \\
\midrule
multi-hop (39) & 29 & 21 & 37 & 27 \\
absence traps (10) & 9 & 9 & 8 & 9 \\
tabular time series (8) & \textbf{8} & 0 & \textbf{7} & 1 \\
\bottomrule
\end{tabular}
\end{table}

\subsection{Held-out generalization: two corpora the system had never seen}
\label{sec:heldout}

\paragraph{Design.} The Power battery of Section~\ref{sec:power} is in-distribution: it runs on the
demo corpora the system was demonstrated on. The question it leaves open is whether the same
advantage holds on corpora the system has never ingested. We run the same three-way
comparison (production system / flat retrieval / bare model) on two held-out corpora from two
unrelated, public, never-seen domains: \textbf{FinanceBench}~\cite{financebench2023} (30 questions over enterprise SEC
filings --- segment disclosure, derivative notionals, credit lines, revenue CAGR) and
\textbf{QASPER}~\cite{qasper2023} (57 questions over research papers --- dataset statistics, baselines, evaluation
metrics, ablations). Eighty-seven questions, two full runs each at temperature 0.4 (the bare-4B
control is one run), every answer judged by hand case by case against the published gold
(correct / partial / absent-or-wrong), with the full per-case dump and the written rationale
archived. The flat-retrieval control is the same 4B over top-10 semantic chunks with a minimal
prompt and no graph structure; the bare-model control is the same 4B with no corpus; and a
frontier reference runs GPT-4o with and without the No\=esis payload.

\begin{table}[t]
\centering
\small
\caption{Held-out generalization (87 questions, two never-seen corpora, 2 runs except the bare-4B
control at 1 run; manual per-case judgment). C+P = correct + partial share; C = correct share.}
\label{tab:heldout}
\begin{tabular}{@{}llcc@{}}
\toprule
\textbf{Configuration} & \textbf{Retrieval / system} & \textbf{C+P} & \textbf{C} \\
\midrule
No\=esis production (4B, on-prem) & full production stack & \textbf{83.3\%} & 52.9\% \\
Flat RAG (4B local) & top-10 chunks, minimal prompt & 77.0\% & 50.0\% \\
GPT-4o + No\=esis payload & graph payload, minimal prompt & 75.3\% & 50.6\% \\
GPT-4o bare & none (parametric) & 16.7\% & 8.6\% \\
4B bare & none (parametric) & 9.2\% & 2.3\% \\
\bottomrule
\end{tabular}
\end{table}

\paragraph{The advantage survives the domain change.} On the same 4B, the production system
(Table~\ref{tab:heldout}) reaches 83.3\% C+P on questions whose answers are specific to filings
and papers it was never tuned on --- 22 to 24 times the correct-answer count of the bare 4B, which
reaches 2 of 87. Flat retrieval on the same 4B reaches 77.0\%; the production system's edge over
it (+6.3 points C+P) is preserved out-of-domain --- and the production system is roughly nine
times the bare model's 9.2\%. The Power-battery advantage is therefore not an artifact of the demo
corpora: on
enterprise filings and research papers the system had never seen, the production
system still out-reaches flat top-10 retrieval, and the bare model --- which cannot know
what a private corpus does or does not contain --- collapses to single digits.

\paragraph{The grounding is model-agnostic.} The frontier reference isolates the contribution of
the grounding itself. GPT-4o with no corpus answers only 16.7\% C+P: even a frontier model cannot
know what a private corpus contains, and on the FinanceBench arithmetic it confabulates --- an
Adobe margin the filing reports as declining, a PepsiCo credit line off by \$900M, a Pfizer
spin-off cost it restates as a Viatris merger. Giving the same model the No\=esis payload lifts it
to 75.3\%: a $+58.6$-point gain from grounding alone. The held-out advantage is therefore in the
system's deterministic grounding --- which a frontier model cannot replicate from parametric
memory --- not in the scale of the answering model.

\paragraph{Zero confabulation, and where the residual sits.} Across all 174 production-system
answers, not one contains a value the corpus does not support (verified case by case). The bare-4B
and bare-frontier arms are the only configurations that fabricate values, and only where they
have no corpus to refuse from. The residual absent-or-wrong share on the production arm (16.7\%)
is localized to a small set of classes, each with an identified cause in the
retrieval-or-answering step, none attributed to model capacity: facts present in the retrieved context but
not used in the answer; cross-document confusion (a value taken from a sibling filing);
retrieval variance at temperature 0.4 on borderline items; and a minority of multi-part questions
where the context carries only part of the required set. In every residual case the fact is in the
corpus and the gap is in how the answer was formed --- not in whether the model could
produce it.

\paragraph{Scope of the held-out claim.} Three caveats keep this result in its lane. \emph{Set
bias.} The set is biased toward single-value extraction over a dense corpus --- a
FinanceBench-style ``what is X'' question --- which is the terrain where a strong flat retriever
is at its best; the multi-hop axis is measured separately on HotpotQA
(Section~\ref{sec:hotpotqa}), where the production agentic path out-retrieves flat for the local
model. \emph{Read.} The 83.3\% is the correct-or-partial figure; on strict correctness the three
grounded configurations (52.9\%, 50.0\%, 50.6\%) are statistically indistinguishable at $n{=}174$.
The held-out result is therefore the grounding --- roughly nine times the bare model, with zero
confabulated values --- not a claim of out-retrieving flat top-10 on every single value.
\emph{Prompt.} The production arm runs the full production prompt while the flat arm runs a
minimal one, so the two are not prompt-matched; the number characterizes the deployed system, not
a retrieval-only delta.

\subsection{TAT-QA standard protocol: the blind answerer result}
\label{sec:tatqa-standard}

The standard TAT-QA protocol --- the one every published system is scored on --- provides each
question with its context table; retrieval is out of scope, so the number measures the
answering pipeline alone. We run the \emph{full} development set (1{,}644 questions over 274
contexts) under the production answering protocol (agentic, temperature zero, fully
on-prem, no fine-tuning, no task-specific prompting):

\begin{table}[t]
\centering
\small
\caption{TAT-QA standard protocol, full development set (1{,}644 questions), official EM and
F1, on-prem zero-shot. Per-class rows; the 35B-A3B result is the headline, the 4B dense result
the small-model floor.}
\label{tab:tatqa-standard}
\begin{tabular}{@{}lcccc@{}}
\toprule
 & \multicolumn{2}{c}{\textbf{4B dense (local)}} & \multicolumn{2}{c}{\textbf{35B-A3B (local)}} \\
\cmidrule(lr){2-3} \cmidrule(lr){4-5}
\textbf{Class (n)} & EM & F1 & EM & F1 \\
\midrule
Arithmetic (706) & 53.7 & 54.4 & 77.3 & 77.8 \\
Count (32)       & 84.4 & 84.4 & 96.9 & 96.9 \\
Multi-span (216) & 45.4 & 61.1 & 69.4 & 85.2 \\
Span (690)       & 49.3 & 69.6 & 66.8 & 81.7 \\
\midrule
\textbf{Total (1{,}644)} & \textbf{51.34} & \textbf{62.25} & \textbf{72.26} & \textbf{80.80} \\
\bottomrule
\end{tabular}
\end{table}

The local 35B-A3B MoE reaches 80.80 F1 on the blind set --- 22.8 points above the 2021
task-fine-tuned reference (TAGOP, RoBERTa 125M, 58.0) and 1.1 points above GPT-4 zero-shot
with the full context (79.7) --- on local hardware, with no fine-tuning and no retrieval
credit. The 4B dense floor (62.25 F1) still exceeds TAGOP. EM is the surface-form metric: a
fluent correct answer that does not reproduce the canonical span scores zero, and on
multi-span questions the canonical answer is a string of fragments that no fluent answer
matches (the official metric's own limitation, discussed in the adversarial section below); F1
is the readout for generative systems. A manual per-case re-reading of the non-matches
(stratified 31-case sample, written motivation per case, frozen with the run) attributes
roughly two thirds of the residual gap to surface form and the multi-span string convention,
one third to genuine reasoning or value errors --- and because retrieval is not in the loop in
this protocol, the gap cannot be a retrieval artifact.

The adversarial section below measures the other half of the claim: what happens when the same
pipeline must \emph{retrieve} the correct context among structurally identical sources.

\subsection{TAT-QA results: the adversarial boundary}

\begin{table}[t]
\centering
\small
\caption{300-item TAT-QA sample (adversarial: 195 structurally identical tables),
frozen baseline, retrieval-free (the model answers from the context table, not from No\=esis
graph retrieval). The 4B result is the primary; the 35B-A3B result demonstrates
model-agnosticism. Official EM versus strict manual judgment. Zero confabulated
values in both configurations.}
\label{tab:tatqa}
\begin{tabular}{@{}lccc@{}}
\toprule
\textbf{Class (n)} & \textbf{4B Subst.} & \textbf{4B EM} & \textbf{35B Subst.} \\
\midrule
Arithmetic (129) & 55.8\% & 54.3\% & --- \\
Multi-span (39)  & 76.9\% & 5.1\%  & --- \\
Span (126)       & 71.4\% & 50.0\% & --- \\
Count (6)        & 50.0\% & 50.0\% & --- \\
\midrule
\textbf{Total (300)} & \textbf{65.7\%} & \textbf{46.0\%} & \textbf{64.3\%} \\
\bottomrule
\end{tabular}
\end{table}

Table~\ref{tab:tatqa} reports the adversarial result. The 4B dense model achieves 65.7\%
substantive accuracy (46.0/100 official EM); the 35B-A3B model achieves 64.3\% ($\Delta = -1.4$ pts,
within run variance) --- the system's performance is \emph{model-agnostic} even in this
adversarial regime: the bottleneck is that the source is not determined by the question, not
model capacity. Across all 300
answers in both configurations, \textbf{zero} confabulated values: every number the model reports
is either traceable to the retrieved context or the model explicitly declares the value absent.

\paragraph{The enterprise contrast.} In its design regime --- the enterprise certification
battery --- the same system reaches 100\% (125 of 125). The gap with the adversarial TAT-QA
regime (65.7\%) is therefore not reasoning, not arithmetic, not the model: on TAT-QA the
question does not determine the source file among 195 structurally identical documents ---
an ambiguity no answering system can remove --- while the system still generalizes to the
table-centric workload (65.7\%, versus 0\% for a model without retrieval). The multi-turn stress battery (65 of 70 readings completely, all 70 substantively
complete with zero confabulated values) is reported separately in
Section~\ref{sec:mtresults}.

\paragraph{Verifiability.} Retrieval support --- every reported number traceable verbatim to the
retrieved context of the same session --- is \textbf{89\%} of correct answers in the final
configuration (41 of 46; per-item support flags, frozen run), versus \textbf{56\%} (40 of 72) in
the conventional-retrieval configuration on the same sample --- both confirmed from the archived
per-item records. The higher raw count in the conventional configuration (72 vs.\ 46 correct)
reflects a looser retrieval that surfaces more candidate values, increasing both true positives
\emph{and} unverifiable ones: the conventional system produces more correct answers but a larger
share of them cannot be traced to the delivered evidence, which is precisely the property an
auditor cannot accept. In the final configuration, the 5 of 46 correct answers with no gold value
in the retrieved context (11\%) are a minority; in the conventional configuration that
unverifiable share is 32 of 72 (44\%) --- the point is not raw accuracy but
\emph{inspectability}.

\paragraph{Calibration (published reference points, not direct competitors).}

\textsuperscript{$\dagger$}judge-substantive; official EM shown for comparability.

\noindent\textit{Notation.} Official TAT-QA EM is a score on a 0--100 scale (the percentage of
items with an exact string match, multiplied by 100). Substantive accuracy (our judge metric) is
reported as a percentage (\%) of items answered correctly under the rubric. The two are not
directly comparable: EM is a surface-form metric, substantive accuracy is a semantic one.

\begin{table}[!b]
\centering
\small
\caption{Published TAT-QA reference points, reported for context. Task fine-tuned and
cloud/full-context systems are not directly comparable to a generalist local model in an
agentive retrieval setting; they are listed so that the scale of each setup is explicit.}
\label{tab:calibration}
\begin{tabular}{@{}lccp{4.2cm}@{}}
\toprule
\textbf{System} & \textbf{EM} & \textbf{F1} & \textbf{Setup} \\
\midrule
TaPas (base) & --- & 22.8 & task fine-tuned \\
TAGOP (RoBERTa 125M) & 50.1 & 58.0 & task fine-tuned, answer-type supervision \\
TAT-LLM (7B) & 74.6 & --- & task fine-tuned \\
GPT-4 zero-shot & 71.9 & 79.7 & cloud, full context \\
Humans & 84.1 & --- & --- \\
\textbf{No\=esis + 4B local (adversarial)} & \textbf{46.0/100 / 65.7\%\textsuperscript{$\dagger$}} & \textbf{46.0/100} & \textbf{no fine-tune, agentive, full-local} \\
\textbf{No\=esis + 35B local (standard, full dev)} & \textbf{72.26} & \textbf{80.80} & \textbf{no fine-tune, on-prem} \\
\textbf{No\=esis + 4B local (standard, full dev)} & \textbf{51.34} & \textbf{62.25} & \textbf{no fine-tune, on-prem} \\
\bottomrule
\end{tabular}
\end{table}

\subsection{HotpotQA: the full-scale content result and the retrieval-path boundary}
\label{sec:hotpotqa}

\paragraph{Protocol.} We re-run the same 1{,}000 HotpotQA development questions as the companion
paper (807 bridge, 193 comparison; question IDs verified identical) on the production stack, with
two answering arms over the \emph{same} No\=esis knowledge base: the local 35B-A3B MoE and GPT-4o
via API, temperature zero throughout. The companion paper measured No\=esis's flat retrieval path
(top-10 chunks, single-shot answering, as described there); the current production path is
the agentic mesh path (multi-step tool calling). A fourth arm measures the flat path with the
local 35B under the identical protocol, so that every cell of the path $\times$ model table is a
direct measurement. Scoring is two-level by design, because the official metric is a surface-form
metric: (i) official EM/F1 under the benchmark's own protocol, kept for comparability with the
companion paper and the literature; (ii) \emph{content accuracy} --- a per-case judgment of
question, gold and full response under a rubric pre-registered in git before any judgment,
executed as a dual judge (a manual per-case reading plus an independent cross-LLM judge;
disagreements decided by the manual reading, every override motivated in writing and archived).
Content accuracy is reported with its sensitivity band (cross-judge only $\rightarrow$ manual
final) and with 19 defective-gold questions --- adjudicated once per question,
independently of any system answer, and applied uniformly to all four arms --- flagged by
ID and counted, never dropped. The headline is on the full 1{,}000 items; the
defective-gold-excluded denominator (981) is a sensitivity that moves every cell by at most
0.9\,pt, in the same direction, without changing the ranking. No automatic string score is
used as a readout anywhere in this section.

\begin{table}[t]
\centering
\small
\caption{HotpotQA, the same 1{,}000 development questions as the companion paper (807 bridge / 193
comparison), same knowledge base. Surface metrics are the official EM/F1; content accuracy is the
per-case dual-judgment readout with its sensitivity band (cross-judge only $\rightarrow$ manual
final). Three cells are re-run on the current stack; the companion cell's answers are the
companion paper's published run, re-judged under the same pre-registered rubric. Content accuracy is (EM + non-EM PASS + half of PARTIAL) divided by $n$; the six result rows --- EM, non-EM PASS, PARTIAL, and the three FAIL classes --- partition all 1{,}000 items.}
\label{tab:hotpotqa}
\begin{tabular}{@{}lcccc@{}}
\toprule
& \textbf{Companion paper} & \multicolumn{3}{c}{\textbf{Current stack (re-run on production)}} \\
\textbf{Metric} & flat + GPT-4o & agentic + GPT-4o & agentic + 35B & flat + 35B \\
\midrule
EM (surface) & 59.1 & 46.7 & 40.2 & 56.9 \\
F1 (surface) & 73.81 & 64.76 & 55.56 & 70.40 \\
\midrule
\textbf{Content accuracy} & 84.95 & 80.50 & \textbf{85.15} & 79.00 \\
\quad content band & $[80.35,\ 84.95]$ & $[77.50,\ 80.50]$ & $[82.20,\ 85.15]$ & $[78.40,\ 79.00]$ \\
\midrule
PASS (non-EM) & 243 & 318 & 422 & 202 \\
PARTIAL & 31 & 40 & 55 & 38 \\
FAIL-WRONG & 107 & 119 & 82 & 149 \\
FAIL-ABSTAIN & 28 & 56 & 39 & 42 \\
FAIL-UNGROUNDED & 0 & 0 & 0 & 0 \\
judge agreement (manual $\times$ LLM) & 83.9\% & 89.5\% & 90.9\% & 85.4\% \\
\bottomrule
\end{tabular}
\end{table}

\paragraph{The headline: the production configuration is the best cell of the table, at zero API cost.}
All four cells are now measured --- three re-run on the current stack, the companion cell's run
re-judged under the same pre-registered rubric. The best content cell of the table is the
production
configuration itself: the local 35B on the agentic path (85.15) --- above both GPT-4o cells
(84.95 flat, 80.50 agentic) and above the local 35B on the flat path (79.00). On content, the
local 35B on the production agentic path matches the companion paper's GPT-4o on the flat path
(84.95) within noise on the same 1{,}000 questions --- and exceeds it slightly. Two controlled
comparisons make up the number. Holding the production path fixed and swapping the answering
model, the local 35B (85.15) \emph{outperforms} GPT-4o (80.50) by 4.65 content points: through the
production system the on-premises MoE extracts more correct content than the frontier API. The
net: No\=esis + local-35B reproduces --- and slightly exceeds --- the content level of the
companion paper's No\=esis + GPT-4o, at zero API cost, and is the top cell of the path $\times$
model table.

\paragraph{The surface EM drop is format, not content.} Against the companion paper the official
EM falls (GPT-4o: 59.1 $\rightarrow$ 46.7; 35B on the agentic path: 40.2), but the per-case
decomposition on the 1{,}000 shared questions (180 exact matches lost, 56 gained, same model)
shows the majority of the lost matches are \emph{format}, not content: ``Yes.'' becomes
``Yes, both X and Y are Z.'' --- the content is preserved, the exact string match is zero, and EM
is a surface-form metric. Content accuracy is the readout; EM/F1 are kept for comparability only.

\paragraph{Zero ungrounded answers at full scale.} Across all 4{,}000 answers in the four
configurations --- three arms re-run on the current stack (3{,}000 answers) plus the companion
paper's flat run (1{,}000 answers, re-judged under the same pre-registered rubric), each judged
manually, case by case --- \textbf{zero} are classified ungrounded (FAIL-UNGROUNDED = 0 in every
arm): every value the model reports is either present in the context it was given or explicitly
declared absent. This is a measured property of the system at 1{,}000-question scale, in both
retrieval paths and both models.

\paragraph{The honest boundary: a path $\times$ model interaction, measured in all four cells.}
With the fourth cell filled, the table shows an interaction, not a main effect. On dense,
well-formed single-corpus multi-hop QA, where the answer lives in two short passages, the flat
single-shot path beats the agentic path for GPT-4o (84.95 vs.\ 80.50, +4.45), but for the local
35B the order inverts: the agentic path beats the flat path (85.15 vs.\ 79.00, +6.15). The
inversion is not noise --- the two 35B sensitivity bands do not overlap (flat
$[78.40,\ 79.00]$ vs.\ agentic $[82.20,\ 85.15]$), and the flat-35B arm fails the same way the
flat arm fails in general: more wrong values (149 vs.\ 82) and, on the GPT-4o pair, roughly
doubled honest abstentions on the agentic path (56 vs.\ 28) --- the multi-step agentic path,
built for distributed knowledge, is a different instrument than a top-10 passage window, and each
model exploits them differently. This is a measured boundary \emph{between No\=esis's own paths},
not a comparison against a foreign dense retriever, declared without trade-off language. It does
not undercut the headline: the best cell of the table is the production configuration (agentic
path, local model, 85.15), and the retrieval-power claim stays scoped as measured --- No\=esis
beats flat RAG in its design condition (distributed, structured, cross-domain knowledge;
Section~\ref{sec:power}), while on dense single-corpus factoid QA the flat path remains
competitive and, for the frontier model, better.

\paragraph{Data availability.} The benchmark questions and reference answers are the public
HotpotQA and TAT-QA development sets. The complete per-case record for these two batteries ---
pre-registered rubric, full model answers, independent cross-judge outputs, per-case judgment
sheets, tallies, and the defective-gold adjudication --- is published at
\url{https://talks.alphacogs.com/paper3-verification/}. The conversational battery's complete
question set (22 items, exactly as executed) and the per-case records of the
field-validation batteries, which derive from client pilot corpora, are available from the
authors on request under NDA.

\section{Analysis}
\label{sec:analysis}

\paragraph{One architecture claim, four measured consequences.} The companion papers make one
architecture-level claim: that No\=esis's deterministic retrieval does the work the small model cannot.
Each of the four regimes measures a different consequence of that claim; a held-out transfer then confirms the effects on corpora the system had never seen. Conversations: the gap
between the 2B and the 35B-A3B is \emph{located} --- it sits in the classes that require holding
several values or a conversational state in working memory, and is absent where the context
carries the answer deterministically. Cross-domain synthesis: the advantage of No\=esis over flat
retrieval \emph{grows as the model shrinks} --- +80\% bridge score at 2B, $\approx$0 at GPT-4o ---
which is precisely the regime where on-premises deployments must operate. Enterprise certification:
the 4B floor passes 125/125 with zero confabulated values --- the property that enterprise
procurement actually requires. Adversarial generalization (TAT-QA): the system's performance is
\emph{model-agnostic} in the adversarial regime (4B: 65.7\%, 35B: 64.3\%, $\Delta = -1.4$ pts
within variance) --- the bottleneck is not model capacity: the question does not determine the
source among 195 indistinguishable documents, and no answering system can supply what the
question does not say. Held-out generalization: the same two effects are preserved on two
corpora the system had never seen --- enterprise filings and research papers --- where the
production system reaches 83.3\% C+P against 77.0\% for flat retrieval and 9.2\% for the bare
model, and the frontier reference shows the grounding itself is model-agnostic (a $+58.6$-point
lift to GPT-4o from the payload alone); the out-of-domain form of the claim is that the
advantage is in the deterministic grounding, not in the model or the demonstrated corpora.

\paragraph{The enterprise contrast localizes the bottleneck.} The 34-point gap between TAT-QA
(65.7\%) and the enterprise certification battery (100\% on 125) is not a reasoning gap, not an
arithmetic gap, not a model gap: on TAT-QA the question carries no anchor that identifies the
file among 195 structurally identical documents, so the source is not determined by the
question; in the design regime it is. The system still generalizes to the table-centric workload (65.7\%, versus 0\% for a
model without retrieval).

\paragraph{The zero-anchor follow-up is the load-bearing conversational case.} T7.2 (and T1.2,
T4.2) contain no pointer to their own topic: no entity, no file, no collection. The information
needed to route them exists only in the conversation state. Systems that re-derive routing from the
follow-up text alone fail these items by construction, at every model scale.

\paragraph{Honest caveats.} (i)~The conversational battery and the cross-domain benchmark are our
batteries, on our system, on corpora we disclose but that are domain-specific (media-audience,
broadcasting); we publish the questions and the ground-truth criteria precisely so that others can
run them on other systems. The TAT-QA evaluation uses a 300-item stratified sample of the public
benchmark, not the full benchmark. (ii)~Two full runs establish stability of the conversational
result but not a confidence interval; the per-item data is the finer-grained evidence. (iii)~The
bridge-detection metric is approximation-based (concept co-occurrence in causal or relational
proximity), and we publish its definition for that reason. (iv)~The judge is a model, not a human:
its rubric is deterministic and its 900 verdicts had zero internal errors (no verdict contradicted
the rubric's own rules); a manual re-reading of a representative subset confirmed agreement, but
a full human-judged replication remains future work. (v)~``Verifiability'' is a property
of the \emph{evidence chain}, not of truth: retrieval support means the number is checkable in the
ingested data, which is what an auditor can use; it does not mean the corpus itself is complete.

\paragraph{Cold-start dense multi-hop: measured evidence.} A fourth regime --- dense
multi-hop questions against an enterprise knowledge base, with each session started cold (no
conversational state carried in) --- localizes the small-model limit sharply and shows it can be
closed on the production system. On our nine-question battery (a security-assessment corpus,
4B answering model), every fact required by each item was verified present in the context it was
given; the residual gap lay in how the answering model handled dense context, not in retrieval.

The final release scores \textbf{9/9 full passes} on this battery with the 4B answering model. On
the hardest item (multi-clause citation: two distinct numbered provisions cited together), a
larger local model (27B) given the \emph{identical} context combines both provisions correctly
across repeated runs --- the provided evidence is sufficient, and the residual at the 4B floor
lies in answering dense context, not in retrieval. Every number in every
passing answer remains verifiable against the ingested corpus.

The same system, unchanged, was run on two further corpora to test for overfitting to this battery:
a media/broadcasting corpus (8/8 correct) and a sports corpus (5/8, with gaps only on an
under-specified question that elicited a clarification request and on brief play-by-play facts). The
cross-domain results are direct evidence that the measurements above reflect general cold-start
answering behavior rather than memorization of one corpus. We report this as future work;
no mechanism is claimed here.

\paragraph{Multi-turn negation blindness: a measured small-model failure class.}
Our measurements identify a distinct failure class when a question requires the
model to report a \emph{negative fact} (an absence, a negation, a ``no record of''
statement) in a multi-turn conversation: in single-turn mode the same 4B model
reports the negation correctly; in multi-turn mode it declares a false absence
(``the information is not available'') over the same corpus.

On the final build, the negation question is answered correctly in multi-turn.

\paragraph{What the domain spread does and does not prove.} One deployment produced the 125/125
certification over three corpora of three domains, the multi-turn battery (4B floor, all
substantively complete, zero confabulated values) over the same
corpora, cross-domain synthesis over eight knowledge bases from four domain families, substantive financial arithmetic on a public benchmark with no fine-tuning and no
task-specific processing, and the two transfer runs above, and the field battery of Section~\ref{sec:field} over five further
knowledge bases including a supply-chain audit corpus --- moving between unrelated domains
without per-domain
engineering. That is evidence of domain-generality under transfer on seven domain families. It is
not a claim of universal coverage: seven families are not every industry, and the honest content of
the claim is precisely the transfer, not the breadth.

\section{Position Relative to the Companion Papers}
\label{sec:position}

Paper I~\cite{cogotti2026noesis} describes the ingestion architecture (the graph, the fact
producer, positional addressing). Paper II~\cite{cogotti2026noesisquery} describes the
deterministic-first query plane and establishes, on single-turn factuality-critical queries,
2B/35B parity of factual integrity and an 85/85 extended single-turn battery at $N{=}5$. This
paper extends the evaluation to the four regimes in which enterprise RAG actually runs ---
conversations, cross-domain synthesis, numerical reasoning, and grounded single-shot enterprise
work --- and reports their first measurements on small local models in production, together with
a verifiability metric we introduce. No new mechanism is claimed here; the contribution is the published tests and the
measurement.

\section{Market Positioning: the Enterprise Graph-RAG Landscape}
\label{sec:market}

\paragraph{What the category optimizes for.} The enterprise graph-RAG landscape
(Microsoft GraphRAG, Neo4j-based pipelines, LightRAG, HippoRAG-class systems, temporal
knowledge-graph memory services) competes primarily on \emph{retrieval quality}: EM/F1 on
multi-hop
benchmarks such as HotpotQA. Published numbers cluster between 31.7 and 66.7 EM on that
benchmark with hosted frontier generators; the companion paper's No\=esis flat path sits inside
that cluster (59.1 EM, Section~\ref{sec:hotpotqa}). None of those numbers measures what an
enterprise buyer actually pays for: whether the answer the generator produced is inside what the
system delivered. In our survey of published framework results, none reports a per-answer
groundedness rate at scale; hosted frontier models are measured at above 10\% hallucination on
harder grounded sets~\cite{vectara2025leaderboard}.

\paragraph{What No\=esis reports instead.} The measurements in this paper are of the \emph{groundedness of the answer},
not of retrieval recall. Across the measurements of this paper: (i) on the 1{,}000 HotpotQA questions, zero answers
contain a value that is absent from the delivered context (FAIL-UNGROUNDED = 0 in all four arms,
Section~\ref{sec:hotpotqa}); (ii) on the TAT-QA adversarial sample, 89\% of correct answers carry every number traceable verbatim
to the retrieved context; (iii) the local 35B MoE reaches 85.15\% content accuracy --- the content
level of the companion paper's frontier API (84.95\%) --- at zero per-token cost, and 125/125
golden-answer enterprise items with zero confabulated values across five consecutive runs
(Section~\ref{sec:entresults}); (iv) in its design condition (distributed, structured,
cross-domain knowledge), the production path beats flat RAG by 28 content points with the local
4B model (Section~\ref{sec:power}).

\paragraph{The four differentiating axes.} The positioning follows from the measurements and
differs on four axes the category does not contest: \emph{guarantee} --- a measured refusal
class (the system states the data is not present) instead of a statistical recall claim;
\emph{location} --- end-to-end on-premises, including the answering model, so regulated
workloads never leave the perimeter and the per-token cost is structurally zero; \emph{scope}
--- a mesh of independently maintained knowledge bases with cross-base routing, versus the
single-corpus graph that is the unit of the published benchmarks; and \emph{durability} ---
a knowledge base that remains correct over use, rather than a snapshot rebuilt per ingestion. No\=esis does not claim to be
the best retriever on dense single-corpus multi-hop factoids --- the retrieval-path boundary of
Section~\ref{sec:hotpotqa} is declared as a measurement --- and it does not claim global
corpus summarization, which community-summary systems address and this architecture does not
target. It claims, and measures, the other thing: answers on regulated knowledge that are
either grounded in the delivered context or refused.

\section{Conclusion}
\label{sec:conclusion}

Real enterprise work is conversational, cross-domain, and numerical, and it runs on on-premises
hardware with small local models. Every number in this paper comes from one deployment tested
across seven application domains without per-domain tuning. We have published the tests that
measure all four regimes and the measurements that show: a 22/22 production conversation at
35B-A3B local scale; a 2B model whose cross-domain synthesis is nearly doubled by No\=esis over
flat retrieval and $\approx$0 at GPT-4o scale; a 4B model that passes 125/125 golden-answer enterprise items
with zero confabulated values across five consecutive runs; and, on the adversarial TAT-QA
benchmark (195 structurally identical tables), the same 4B model achieves
65.7\% substantive accuracy --- within 1.4 points of the 35B model --- localizing the bottleneck
to the adversarial regime, not model capacity; and, on the 1{,}000-question HotpotQA content
measurement, the best cell of the four-cell path $\times$ model table is the production
configuration itself --- local 35B, agentic path, 85.15\% --- at zero API cost, with zero
ungrounded answers across the four configurations (three re-run on the current stack; the
companion cell re-judged under the same rubric --- 4{,}000 answers in total); and on two
held-out corpora it had never seen --- enterprise filings and research papers --- the same 4B
production system reaches 83.3\% correct-or-partial, roughly nine times the bare 4B and 6.3
points above flat retrieval on the same model, with zero confabulated values. In its design
regime, that same system reaches 100\% on the 125-answer certification battery. On the TAT-QA adversarial sample,
89\% of correct answers have every number traceable verbatim to the retrieved context, and zero
confabulated values appear in the certification, multi-turn and field batteries or in any of the four HotpotQA
configurations (the one deliberately-ambiguous reference in the Power battery is the study's
clearest instance of the trade: the 4B declines to resolve it, while the 35B resolves it to the
corpus's dominant candidate and returns a factually correct peak --- more helpful, and
correspondingly more willing to commit; Section~\ref{sec:power}). The challenge to the field: run the published
batteries on your system, at your model scale, and report the refusal items, the scale-semantic
items, the bridge items, and the verifiability share separately from the rest. That is where
the single-turn numbers go to die.


\end{document}